\documentclass[manuscript,screen]{acmart}
\usepackage{longtable}
\usepackage{multirow}
\usepackage{booktabs}
\AtBeginDocument{%
  }

\copyrightyear{2026}
\acmYear{2026}
\begin{document}

\title{A Qualitative Study of Ethical Practices in Production Machine Learning Systems}

%\author{blinded}
%\correspondingauthor
%\email{}
%\orcid{}
%\author{}
%\email{}
%\affiliation{%
%  \institution{}
%  \city{}
%  \state{}
%  \country{}
%}

\author{Robert Alan Clements}
\affiliation{%
 \institution{University of San Francisco}
 \city{San Francisco}
 \state{California}
 \country{United States of America}}
\email{rclements@usfca.edu}

\author{Shubham Atreja}
\affiliation{%
 \institution{University of San Francisco}
 \city{San Francisco}
 \state{California}
 \country{United States of America}}
\email{satreja@usfca.edu}

\author{Nicole Smith-Vaniz}
\affiliation{%
 \institution{Center for AI and Data Ethics}
 \city{San Francisco}
 \state{California}
 \country{United States of America}}

\renewcommand{\shortauthors}{}

\begin{abstract}
  Machine learning systems are frequently deployed for high-risk use cases, from evaluating loan applications to predicting recidivism. The ethical issues surrounding the research and development of machine learning algorithms  are well-documented. However, far less is known about how these issues are handled in practice once algorithms leave the lab and are deployed in real systems. In particular, there is limited empirical research on how industry practitioners identify and mitigate ethical issues throughout the ongoing deployment and lifecycle of machine learning systems. Using a mixed-methods approach, we surveyed 32 and interviewed 14 industry practitioners to assess the most common ethical issues discovered during the deployment of ML systems, their solutions, and how organizations prioritize handling them. Our findings highlight inconsistent ethical awareness and action at the organizational level, suggesting a need for regulatory policies that standardize AI governance and for formal industry-wide ethics training for practitioners.
\end{abstract}



\received{20 February 2007}
\received[revised]{12 March 2009}
\received[accepted]{5 June 2009}

\maketitle

\section{Introduction}

Machine learning (ML) systems are increasingly being used in high-stakes domains such as healthcare, insurance, finance, credit, defense, and policing \cite{rashidAIRevolutionizingIndustries2024}. These systems are responsible for making decisions that may have adverse consequences for their customers as well as the general public, and may expose organizations to legal and reputational risks. For example, ML models in insurance may wrongfully deny customer claims, or disproportionately allocate resources to different racial groups \cite{obermeyerDissectingRacialBias2019a}. Applications for loans or lines of credit might be denied based on ethnicity or location \cite{bartlettConsumerlendingDiscriminationFinTech2022}. Individuals may be mistakenly identified as a criminal suspect due to facial recognition technology \cite{jshedlockaclugaorgMoreDozenWrongful2026}. Criminal suspects can be denied bail based on a recidivism predictive model \cite{angwinMachineBias2022a}. These are not hypothetical scenarios; they represent documented failures that may have been avoided if different technical or operational choices were made during project planning and system development.

Given the inherent ethical risks in ML systems, there is a large body of research on organizational and technical data-driven solutions. Several ethics frameworks have recently been introduced in academia, governmental organizations, and in the private sector \cite{henderiDevelopingSustainableTechnology2025, anthuvanAIC2CConsciousConscience2025, seppalaEthicalAIPrinciples2021a, DeployingGovernance2021}, to document organizational approaches to ML and AI risks. These frameworks typically describe high-level goals of creating, deploying and using ML and AI ethically, without getting into specific low-level technical details. While these frameworks provide useful scaffolding, it is important to understand the ecosystem of technical methods that would necessarily be utilized for satisfying the framework’s goals. For example, some technical solutions make adjustments to the input data used for training ML models, or how the ML model is trained, or the ML model’s output data, to ensure that the model is unbiased. Some solutions maintain privacy by transforming input data so that it is not identifiable, or through other privacy-preserving ML methods, or data governance processes. Some solutions enable transparency by increasing the interpretability of a model through explainability methods and visualizations. Many of these solutions are based on mathematical, computational, or probabilistic methods, and are mostly inaccessible to legal, compliance, product and project management, and ethics teams. Therefore, the responsibility for suggesting and implementing these solutions often falls on the engineers and scientists that implement the ML system. 

\begin{figure} 
\centering
{\includegraphics[width=1\textwidth]{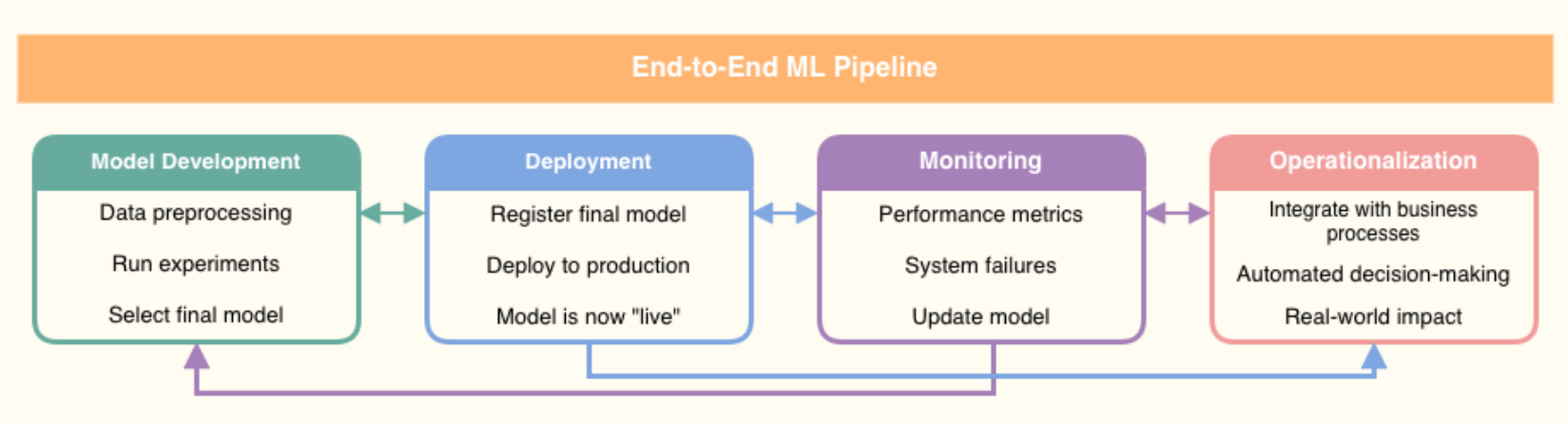}}
\caption{The end-to-end ML pipeline, from Model Development to Operationalization.}
\label{mlpipeline} 
\end{figure}

The set of processes and best practices for developing ML models, deploying them in production environments, and maintaining them after they have been deployed is often called machine learning operations (MLOps) \cite{kreuzbergerMachineLearningOperations2023}. The end-to-end ML pipeline, as shown in Figure~\ref{mlpipeline}, can be broken down into the following stages: ML model development; model deployment; model maintenance; and operationalization. In the development stage, the ML model is trained by running experiments, trying different types of algorithms, parameters, and data sets to find the overall best model. Once experiments are completed, a final model is selected for deployment and registered using a model registration system. From here, the model is deployed into a production environment where it will go live and begin making predictions on real data. Once the model is deployed, it is monitored for system failures and prediction errors, and is updated and maintained when things go wrong. The model's predictions, or outputs, are then fed into a decision-making process where those predictions lead to operational actions. This transition from model output to operational action represents the moment where algorithmic decisions make a real-world impact, placing the ethical burden of these actions on the MLOps pipeline. 

Each stage of the MLOps pipeline is executed by a team of data science practitioners, with titles such as MLOps Engineer, Machine Learning Engineer, AI Engineer, Data Engineer or Data Scientist. \citet{sureshFrameworkUnderstandingSources2021a} show that different harms can enter the pipeline at nearly every stage, reinforcing the argument that practitioners across all stages of the MLOps pipeline should be aware, or informed, of all ethical risks, and should have expert knowledge of what mitigation measures exist and how to implement them. By understanding what these teams currently do in practice, we can discover what methods are widely adopted and the extent to which organizations prioritize ethical risks. However, industry transparency is often limited by intellectual property (IP) concerns. This ‘walled garden’ makes it difficult for academia to assess the real-world prevalence of these risks and the efficacy of technical risk mitigation methods \cite{scheuermanWalledGardenChallenges2024a}. To address this gap, in this paper we provide a detailed exploration of how ML practitioners identify and mitigate ethical considerations that arise in the lifecycle of ML systems through an interview and survey study.

In the following section, we discuss ethical considerations in ML systems, providing high level context on those relevant to our research, governance frameworks in place to address such matters, as well as academic work examining best practices and organizational approaches for their mitigation. We then describe our contribution to this literature and expand on our survey and interview methodology, followed by a presentation of our findings. We end the paper with a discussion of common themes and implications deduced from these findings, suggestions, and potential directions for future research.

%Introduce the study and its purpose: a survey of practical hands-on approaches to mitigating harms, focused on individuals on MLOps/ML Engineering teams in industry and the methodologies/tools actually used, along with an evaluation of organizational approaches to dealing with these issues. Frame our research around exploring how practitioners experience ethical dilemmas, in contrast to research on ethical frameworks or ethics mitigation techniques.

\section{Background and Literature Review}
\label{sec:ethical_issues}

\subsection{Ethical Concerns in ML Systems}

Recognizing their capacity for harm yet expanding societal use cases, academia, industry, regulatory bodies, and the public at large bear concerns regarding the ethics of ML system deployment. Data privacy remains a top focus in ML ethics discourse given the potential for sensitive data to be leaked to or from a model \cite{salemMLLeaksModel2018, dixitDeepLearningAlgorithms2021a, boutHowMachineLearning2022, al-khassawnehReviewArtificialIntelligence2023}. Adversarial attacks present one of the greatest risks to ML security, in which an attacker attempts to learn or alter a model's performance. User data collected by a model can be similarly vulnerable to adversaries or bugs. For example, in 2023, ChatGPT was reported to have leaked information from users' conversation history and payment-related data, highlighting the default behavior of collecting users’ chat data \cite{kingUserPrivacyLarge2025} without de-identifying it. These concerns are especially relevant to those responsible for safeguarding private data when considering their compliance with existing data privacy laws, such as the Health Insurance Portability and Accountability Act of 1996 (HIPAA), the EU's General Data Protection Regulation (GDPR), and the California Consumer Privacy Act (CCPA) \cite{dasSecurityPrivacyChallenges2025}.

When ML systems cause harm, accountability becomes a concern because it is difficult to identify a responsible party. To illustrate, autonomous vehicles have caused fatal accidents, sparking questions of liability across legal bodies \cite{chouguleComprehensiveReviewLimitations2023, mensahAIEthicsBias2023, maccarthySettingStandardLiability2025}. Moreover, in terms of opportunities for model misuse, such as the creation of deepfakes, there is a similar lack of clarity in determining the agent or body to be held accountable or penalized \cite{mensahAIEthicsBias2023}. Some legal bodies, such as state governments, have decided to hold the model's users accountable \cite{pa_act125_2024, pa_act35_2025}, while others, such as the United States congress, place liability upon those who disseminate such content. Liability is further muddled by lack of interpretation of defense scopes of such regulations, as well as definitions for the behavior that qualifies as punishable \cite{TAKEITAct}.

Transparency and explainability present additional challenges. Many advanced ML models are referred to as "black boxes" because even their creators are unable to understand how they combine variables to make outputs, and if such variables are known, their complicated functions can make the ways in which they are related impossible for a human to understand \cite{sayanEmbeddingAIGovernance2025, rudinWhyAreWe2019}. Models that lack interpretability may yield misleadingly high accuracy during validation testing, leading model developers to believe the model would perform well if deployed \cite{bellPragmaticFramesSpurious2026}. In high-stakes domains, such as diagnosing a medical condition, this could lead to significant harm. For example, a deep learning model to detect pneumonia from chest X-rays picked up a confounding variable in its training data that it learnt to associate with different likelihoods of pneumonia \cite{zechVariableGeneralizationPerformance2018}, which, if deployed, may have missed cases of pneumonia, leaving patients without treatment.

An additional area of concern surrounding ML deployment is bias and fairness, given the potential for ML systems to perpetuate or perhaps even amplify existing societal biases \cite{mensahAIEthicsBias2023}. Being that models learn from training data created and curated by humans, and, likewise, are validated and deployed by humans, they are subject to inheriting human biases throughout the development pipeline \cite{crossBiasMedicalAI2024}. Biased ML models have already caused discrimination in high-impact contexts such as healthcare, law enforcement \cite{jacksonSettingRecordStraight2020, belenguerAIBiasExploring2022}, and hiring \cite{busuiocAIAlgorithmicOversight2022a, richardsonDirtyDataBad2019, mensahAIEthicsBias2023, dastinAmazonScrapsSecret2022}. In many cases, the ethical issues surrounding ML deployment interact with and compound one another \cite{sayanEmbeddingAIGovernance2025}. For example, in terms of transparency and bias, if a black box model's reasoning in determining its output were biased, this bias may be unbeknownst to its users, given its internal decision-making rationale is not "inherently interpretable" \cite{busuiocAIAlgorithmicOversight2022a}.  

\subsection{Responsible AI Frameworks}

In response to these concerns, various forms of responsible AI governance have emerged. In terms of frameworks, researchers, professional organizations, and policy bodies have published ethical AI principles and guidelines \cite{fjeldPrincipledArtificialIntelligence2020, hagendorffEthicsAIEthics2020, jobinGlobalLandscapeAI2019}. These frameworks work to establish non-binding, high-level expectations for AI to be lawful, ethical, and robust. One of the most influential examples of responsible AI frameworks is the European Commission's Ethics Guidelines for Trustworthy Artificial Intelligence, emphasizing principles such as human rights, fairness, accountability, and transparency \cite{aihleg2019ethics, aihleg2020altai}. The Organization for Economic Cooperation and Development (OECD) and UNESCO have also introduced initiatives to reinforce high-level policy standards for responsible AI \cite{oecd2019recommendation, HowCountriesAre2023}. 

In addition, regulatory bodies have sought to address AI ethics concerns, mandating principles from conceptual frameworks and similar values in practice. The European Union's (EU) General Data Protection Regulation (GDPR) is of relevance given its influence in global data governance \cite{labadieBuildingDataManagement2023}, setting the standard for data collection, storage, and processing. Building on the GDPR and principles arising from responsible AI frameworks, the EU has since introduced regulatory efforts to specifically address artificial intelligence, most notably, the AI Act. Adopted in 2024, it reflects many of the principles detailed in responsible AI frameworks and establishes a risk-based framework that imposes strict requirements on high-risk AI applications and prohibits certain harmful uses altogether. While this act spans across the EU \cite{kopEUArtificialIntelligence2021, euaiact2024}, AI regulation in the United States remains decentralized and sector-specific \cite{henderiDevelopingSustainableTechnology2025}. 

Although ethical and regulatory frameworks piece together a vision for responsible AI, they primarily define the what rather than the how \cite{morleyWhatHowInitial2020, hagendorffEthicsAIEthics2020}. \citet{hagendorffEthicsAIEthics2020} found that 80\% of the examined 22 major ethical AI guidelines failed to provide substantive requirements for how to make their development or use "ethically sound". With such ambiguity in how to apply these frameworks across differing fields, systems, and organizational contexts, their implementation and integration into real-world workflows is left far from black and white  \cite{birkstedtAIGovernanceThemes2023, hagendorffEthicsAIEthics2020, mittelstadtPrinciplesAloneCannot2019, morleyWhatHowInitial2020, sayanEmbeddingAIGovernance2025}. Moreover, frameworks are not enforced beyond voluntary, non-binding cooperation between ethicists and those in research or industry. Therefore, how or if they are to be implemented in practice remains unclear. To understand how ethical AI is being implemented, we must therefore look toward work detailing what internal organizational AI governance looks like.

Although machine learning has been used in organizational practice since before the 21st century \cite{cristofaroSurfingAIWaves2025}, there have been surprisingly few studies researching their real-life internal governance. Of the limited existing research exploring how ethical AI is implemented in real-world settings, case study approaches, as well as interviews and surveys with experts or organizations, are prominent. These works examine the methods organizations use to ensure the development of robust AI that does not introduce negative impacts. Many of these works aim to provide practical frameworks for organizations seeking to implement ethical AI governance or highlight effective practices \cite{henderiDevelopingSustainableTechnology2025, anthuvanAIC2CConsciousConscience2025, seppalaEthicalAIPrinciples2021a, DeployingGovernance2021}, and in doing so, steer away from providing a more summative report of current practices in the ethical AI implementation landscape. 

For works that do provide insight into current practices, ethical measures are described in a high-level fashion, being implemented across a structure comprising the following levels: strategic, operational, functional (project), and implementation; however, these publications do not thoroughly represent the perspectives of those implementing ethical AI on the ground level, with many focusing on leadership roles such as COOs \cite{DeployingGovernance2021}, unspecified “AI professionals” \cite{henderiDevelopingSustainableTechnology2025}, management level experts \cite{seppalaEthicalAIPrinciples2021a}, or even Chief Marketing Officers \cite{anthuvanAIC2CConsciousConscience2025}, who are largely removed from the engineering process and may offer more idealistic perspectives for external relations. Moreover, much of the work documenting internal AI governance implementation is five years old or older \cite{DeployingGovernance2021, seppalaEthicalAIPrinciples2021a} - considerably outdated given the rapidly changing AI landscape. This leaves unclear how the implementation of such practices may have changed as the AI landscape has matured. It is also notable that many of these works are not based in the United States, raising questions concerning how a lack of regulatory measures may limit ethical AI implementation in United States settings.

To address this gap in the literature and provide an empirically-grounded account for what current engineer-level ethical AI implementation looks like, the present study examines how MLOps practitioners across industries report implementing governance practices related to data protection, deployment oversight, fairness, and transparency within their organizations. Through a mixed-methods approach combining survey and interview formats, the study details which areas of ethical AI are well understood and implemented in MLOps, which best practices, if any, are used, and potential differences in adoption patterns across industries, organization size, or ML systems. In doing so, this study presents a snapshot of how ethical AI is being implemented in MLOps environments, primarily across North America, and highlights ethical AI principles and best practices that have yet to be thoroughly implemented.

\section{Methods}

To examine how industry practitioners navigate ethical issues in MLOps, we employed a mixed-methods design consisting of anonymous surveys and semi-structured interviews. Our goal was to capture practitioners’ everyday practices and decision-making processes when encountering ethical issues in the development, deployment, and maintenance of ML systems. We conducted in-depth interviews to develop a rich understanding of practitioners’ day-to-day work and how ethical considerations emerge in operational settings. Because discussions of workplace practices and ethical concerns may involve sensitive organizational contexts, we also offered participants the option to submit anonymous survey responses, enabling individuals to share experiences that they might be reluctant to discuss in identifiable interview settings.

Participants were industry practitioners whose roles involved building, deploying, or maintaining ML systems. Eligible job titles included roles such as machine learning engineer (MLE), data scientist (DS), AI engineer, technical lead, or similar positions responsible for production ML systems. Because practitioners with hands-on experience in production ML systems represent a relatively small subset of the broader technology workforce, the resulting pool of eligible participants was limited.

The study protocol was reviewed and approved by the University of San Francisco's Institutional Review Board (IRB
Protocol \#2226). In the following subsections, we describe our participant recruitment, survey design, interview protocol, and data analysis procedures.

\subsection{Participants}

Our recruitment strategy for both surveys and interviews relied on personal networks, purposive sampling, and snowball recruitment. Recruitment messages were distributed through channels including professional social media (e.g., LinkedIn posts, Slack channels) and our university’s alumni mailing lists. Participants were also encouraged to share the study with colleagues who met the eligibility criteria.

To ensure that interview participants had relevant professional experience, we limited recruitment to channels that allowed us to verify their credentials. Eligibility was determined primarily by position titles (e.g., MLE, DS) and manual verification of professional profiles, typically via LinkedIn. We verified that participants had experience building, deploying, or maintaining ML models in production environments with real users.

Throughout recruitment, we sought to include participants with diverse professional backgrounds and organizational contexts, including variation in industry sector, job role, and geographic location. Table~\ref{demos} shows the details of the 14 interview participant details. Participants who completed interviews received USD \$50 compensation as a token of appreciation for their time. One participant respectfully declined the compensation. 

For the survey component, we also distributed the survey link on Reddit communities focused on ML and data science to enable broader, more anonymous participation. Survey participants were entered into a raffle for two \$50 gift cards. No identifiable information (including email addresses) was linked to survey responses, preserving the anonymity of survey data. Table~\ref{survey} in Appendix~\ref{app:data_table} summarizes the demographics of our 32 survey participants. None of the interview participants reported completing the survey, ensuring that the interview and survey datasets remained independent. 

\begin{table}[htbp!]
\begin{tabular}{lccclc}
\textbf{Code} & \multicolumn{1}{l}{\textbf{Position Title}} & \multicolumn{1}{l}{\textbf{Years of Experience}} & \multicolumn{1}{l}{\textbf{Employer Size}} & \textbf{Industry Sector} & \multicolumn{1}{l}{\textbf{Country}} \\ \hline
IR1 & DS & 1-3 years & 51-500 & Business Consulting and Services  & USA\\
IR2 & DS & 5-10 years & 50k+ & Financial Services& USA\\
IR3 & DS & 5-10 years  & 50k+ & Software Development & USA\\
IR4 & AIE & 5-10 years & 5k-50k& IT Services  & USA\\
IR5 & SWE & 5-10 years & 50k+ & Software Development & USA \\
IR6 & MLE & 3-5 years & 501-5k & Healthcare & USA \\
IR7 & DS & 5-10 years & 1-50 & Technology, Information and Media & USA \\
IR8 & AIE & 3-5 years & 51-500 & Software Development & USA \\
IR9 & DS & 1-3 years & 50k+ & Insurance & USA \\
IR10 & CTO & 1-3 years & 1-50 & Business Consulting and Services  & India\\
IR11 & DS & 1-3 years & 5k-50k & Biotechnology & USA \\
IR12 & MLE & 5-10 years & 501-5k & Software Development & USA \\
IR13 & DS & 5-10 years & 5k - 50k & Financial Services & India \\
IR14 & MLE & 3-5 years & 1-50 & Robotics and Automation & USA               
\end{tabular}
\caption{Participant Details. DS: Data Scientist; MLE: Machine Learning Engineer; CTO: Chief Technology Officer; AIE: AI Engineer; SWE: Software Engineer}
\label{demos}
\end{table}

\subsection{Interview Protocol}

We conducted semi-structured interviews over Zoom between September 2025 and January 2026. Each interview lasted between 30 and 60 mins. Two authors conducted all interviews in English. With participants’ permission, interviews were audio recorded for transcription and analysis.

Each interview began with background questions to understand participants’ professional roles, organizational contexts, and the types of ML systems they had worked on. We then asked participants to describe specific ethical issues they had encountered in their work. When participants found it difficult to recall examples, we provided prompts referencing commonly discussed areas in ML ethics—such as model fairness and bias, data privacy, and explainability—to help elicit relevant experiences. For each issue discussed, we asked follow-up questions to understand when in the ML pipeline the issue was identified or raised, which processes were used to address it, and how the effectiveness of the implemented solution was evaluated. We also used these incident-based discussions as entry points to explore broader organizational practices related to ML ethics. For example, we asked participants whether their organizations had formal governance mechanisms, review processes, or dedicated teams responsible for addressing ethical concerns. Finally, we concluded each interview by asking participants about emerging ethical challenges they anticipate encountering with recent developments in ML systems, including Generative AI (genAI). The complete interview protocol is provided in Appendix~\ref{app:interviews}.

\subsection{Survey Instrument}

The survey included a combination of multiple-choice questions (some of which allowed multiple selections) and open-ended questions. All questions required a response, and were divided into six sections: characteristics about the participant’s role and organization; data privacy; bias and fairness; transparency and explainability; ML/AI governance; and open-ended questions. The data privacy section examined the handling of personal data across both training and inference stages, including the presence of auditing mechanisms and other safeguards. The bias and fairness section focused on testing for bias, the methods and metrics used, and any mitigation strategies applied. The transparency and explainability section explored how model decisions are communicated to internal and external stakeholders. The governance section addressed organizational oversight processes, including approval workflows and the use of formal guidelines. Finally, the optional open-ended section invited participants to reflect on gaps in their current practices and identify emerging ethical challenges. Nearly all questions included an “Other” option, and the remaining response options were created based on a combination of domain expertise and prior literature on approaches to mitigating ethical issues. See Appendix~\ref{app:surveys} for the full list of questions and possible responses. 

\subsection{Analysis}

A total of 14 participants completed interviews, and 32 participants completed the survey. Because the interview and survey data were collected through separate channels and were not linked at the participant level, we analyzed the two datasets independently.

\subsubsection{Interview Data} 

All interviews were audio recorded with participants’ permission and transcribed using Zoom’s transcription service. Two authors then manually reviewed each transcript and corrected transcription errors as needed prior to analysis. Both authors had prior experience developing and deploying ML systems, and one author also had prior experience conducting qualitative data analysis. We used the open-source tool QualCode \footnote{https://qualcoder.wordpress.com/} to organize transcripts, manage codes, and support the coding process.

We analyzed the interview data using a hybrid deductive–inductive coding approach outlined by \citet{feredayDemonstratingRigorUsing2006}. We began with an initial codebook developed from two sources: (1) the two authors’ prior industry experience with ML development and deployment, and (2) prior literature on responsible AI and ML ethics reviewed in Section~\ref{sec:ethical_issues}. This initial codebook included categories for commonly discussed ethical issues in ML practice, such as bias and fairness, data privacy, and transparency/explainability, as well as codes related to how ethical issues were identified, how they were mitigated, and what formal organizational processes existed to govern responsible technology practices. The two authors met multiple times to refine the codebook and establish shared definitions for each code. They then independently coded the interview transcripts. Throughout this process, the authors used ongoing discussions to resolve ambiguities, compare interpretations, and reconcile coding disagreements.  

When coding the interview transcripts, the two authors applied the deductive codebook and also assigned new inductive codes when transcripts reflected themes not adequately captured by the predefined categories. These emergent codes either introduced entirely new thematic concepts or extended existing codes to better reflect patterns observed in participants’ accounts. For example, when the topic of emerging issues came up, the resulting conversations overwhelmingly led to discussing the organization’s new ventures into genAI, and of its associated issues. 

After all transcripts had been coded, the authors iteratively grouped related codes into higher-level themes that captured recurring patterns across participants’ descriptions of ethical issues, organizational processes, and mitigation practices. The final codebook and summary statistics are provided in Appendix~\ref{app:codebook}.

\section{Results}

Across our interviews and survey, participants described the ethical issues and emerging concerns they encountered in their work, as well as the organizational structures, formal or informal, that shaped how those issues were handled.

\subsection{Ethical Issues in Practice}

\subsubsection{Privacy}

Data privacy was the most consistently understood ethical issue across both interviews and the survey. Participants could readily identify who owned data governance in their organizations. They also tended to discuss privacy less as an abstract ethical concern and more through concrete institutional mechanisms such as data governance and client contracts. As interview respondent 10 [IR10] noted, "the primary concern the client had was with respect to security, that the data should essentially continue to be theirs [...] we agreed, and we are respecting that". 

A significant portion of participants, roughly half of interviewees, reported that their work did not involve personal data at all. For many, upstream engineering teams anonymized all the personal data before it entered the ML pipeline, which they saw as effectively resolving privacy concerns. For others, risk was low because of their specific application domain. As one participant [IR14] noted, "typically they are wearing a lot of PPE because [their workplace] requires it, so it's very hard to identify people from these photos anyway." 

However, the growing use of third-party LLMs had introduced a new concern that their internal organizational mechanisms felt ill-equipped to address. As IR1 put it: "the prospect of leaking confidential data to an LLM, I think that's probably our biggest danger." We saw the same concern from one of the survey respondents: “A lot of us use LLMs to aid in our development, there may be possibility of company data being shared into these LLMs intentionally or unintentionally” [SR25]. Many turned to enterprise agreements as a safeguard, the same logic that governed their handling of client data more broadly. IR10 specifically drew an analogy to other familiar tools: "we're essentially using [AI Model]’s enterprise accounts [...] Contractually, they should not be using that data for training or for anything whatsoever - it's kind of similar to the way SharePoint or Google Drive work." However, trust in these protections was not always assured, as another participant [IR13] quipped, "they are just adding a line on their website that we won't store your data. But then what's the proof?"

Some of these patterns were also echoed in the survey data. Anonymization was the single most commonly selected approach to handling personal data before training (41\%), and a significant number of respondents reported using no personal data at all (38\%). Half of the respondents (50\%) reported regular internal or external audits for data privacy compliance, although close to a third (31\%) were not sure whether their organization conducted such audits at all. One survey respondent wrote: “We have Data, Ethics and Privacy review mandatory for any new ML project. Data stewards need to explained what PII data is used, bias modelling for important dimensions like gender […]” [SR26].

\subsubsection{Bias and Fairness}

Unlike data privacy, algorithmic bias was a less consistently understood topic across both interviews and the survey. While participants could readily discuss privacy in terms of institutional responsibilities and contracts, conversations about bias required more prompting and revealed less shared vocabulary. One participant captured this relative prioritization directly, “I would say some of the issues [matter] much more than others for us, like, fairness and biases, probably much less than privacy protection” [IR12].

For many participants, bias was understood primarily as a data quality problem - ensuring diverse, representative inputs rather than examining model outputs or their disparate impact. Some reframed bias in technical performance metrics like overfitting. One participant shared how they perceived bias, "not in the traditional sense of demographic bias, but the concern is more about overfitting a certain context. Ideally, we want our algorithms to be diverse enough to work across many contexts […] so for that, I guess you need more data" [IR14]. Some participants also mapped bias onto business-relevant dimensions. One participant [IR9] noted: “We almost never break things down based on demographic stats or anything. When we do kind of break things down, it's usually to explore a business interest […], like folks who are just transferring from a different company.” Together, these suggest that participants had working definitions of bias, but ones organized around technical and business concerns rather than demographic impact.

When participants did encounter demographic skew or sensitive features in their data, their responses tended to be ad hoc rather than grounded in any systematic approach to fairness or harm reduction. One participant described identifying a female skew in gender prediction outputs but normalized it against a business assumption: "the [groundtruth] true dataset had more females, so when I trained the model and predicted on other datasets, I got the same percentage, like, 60\% females and 40\% males. I felt that there is a bias here, but our overall notion is that females shop more [than males] and we just saw that" [IR7]. In another case, a participant recounted a scenario where race had been inadvertently included as a feature in an ad targeting model. As they recounted, “there was no legal team or any security review in place - the team realized that this was happening, and went ahead and removed that feature directly themselves” [IR5]. Consistent with this, the term "model fairness" and its associated metrics were never mentioned by any interviewee, which is a notable gap given the ubiquity of this vocabulary in both academic literature \cite{pessachReviewFairnessMachine2022} and the availability of popular open-source tools such as Fairlearn \cite{weertsFairlearnAssessingImproving2023} and AI Fairness 360 \cite{bellamyAIFairness3602018}, suggesting a broader disconnect between how bias is framed in research versus industry. This disconnect  translated directly into practice. In the absence of formal bias assessment, the de facto signal for whether a model was producing harmful or disparate outputs was client feedback. As one participant put it, "the clients haven't complained," adding that "the clients also do not have any benchmark that whether our data is correct or not" [IR7]. Formal bias and fairness assessments were absent across nearly all interviews, and no bias mitigation techniques were performed by any interviewee. This pattern was also reflected in survey responses, where 50\% of respondents selected "not applicable" for bias testing methods and 56\% for bias solutions. Notably, 25\% of survey respondents reported that bias and fairness testing was mandatory for all systems before deployment, a finding that stands in contrast to what was observed across interviews, and is likely due to the higher representation of regulated industries such as healthcare and finance in our survey responses. 

\subsubsection{Transparency and Explainability}

Both explainability and transparency were broadly familiar to our participants though what they emphasized in their responses varied considerably. When asked about transparency, participants focused on operational documentation such as manuals, usage guides, and troubleshooting support rather than anything more specific about the model or the data. As one participant [IR14] put it, " [transparency] that's more about well-documentation on usage and pain points and troubleshooting, rather than us explaining what this algorithm is doing […]." Broader perspectives on transparency were limited, with participants often gravitating to more concrete questions about model explainability when the topic arose.

On explainability, many participants described using tools internally during model development to better understand model behavior. SHAP values and partial dependence plots were commonly mentioned: "we use SHAP [...] to kind of understand how the features are playing across. What features are coming up? Why is this feature coming up?" [IR2]. In computer vision contexts, attention maps served a similar purpose. 

External explainability - providing an account of model behavior to clients, end users, or regulators - varied more among participants. For many, the question simply did not arise based on their client or deployment context. As one participant [IR13] noted, “had our client been a tech company, then probably we would have faced that [explainability] problem. But since we are using [model] just for the operations part - for the automation and efficiency, nobody asked about the explainability.” For one participant, that level of external disclosure was actively discouraged - "we would only explain the things that are exposed to the customer... the algorithms are IP. So, explaining a lot of the algorithm to the customer is basically leaking IP to the customer" [IR14].

Where external explainability was practiced more consistently, it was tied to regulatory requirements. One participant working in the insurance industry described how pressure from state departments of insurance had shaped their modeling approach entirely: "there's a lot of pressure from each state [...] every single state will bombard us with questions about every model...that's why we still rely on GLMs, not because they necessarily perform the best or are the easiest to build, considering all the feature selection, but [...] there is a really big focus on just making it super simple and explainable, to the point where we build [a tool] that will like anybody can take their information and then like, just follow it step by step to get their [explanation]” [IR9].  It is worth pointing out that the interview sample, which skews toward software, IT services, and consulting, included fewer participants from regulated industries where such requirements are most likely to apply.

This helps contextualize a divergence in the survey data: 66\% of respondents reported using formal internal documentation, such as model cards or SHAP, while 56\% reported providing on-demand explanations to external users. As with bias, this likely reflects the higher proportion of regulated-industry respondents in the survey, with healthcare, finance, and government together representing nearly half of respondents.

\subsubsection{Emerging Issues}

Beyond the issues discussed above, participants also pointed to a set of concerns on the horizon, particularly tied to the growing adoption of generative AI. These concerns largely centered on whether outputs from AI systems could be trusted, what would happen to jobs and accountability as automation expands, and how new tools would open up new categories of risk that participants had not previously had to consider. Because these issues are still emerging, participants' approaches to them were also still taking shape.

The most widely raised concern was output reliability. As IR6 put it, "I think it's just, you know, how can we set better guardrails, and how can we evaluate our LLMs better [...] especially as we move towards agentic systems or multi-agent systems. We need to set up some sort of pipeline or protocol to prevent hallucinations or validate outputs." IR13 offered a concrete example of this concern: "when DeepSeek was introduced everybody was excited, like, this is cheaper and very efficient. But if someone asked where is [city A], right, it was showing that it is in [the wrong country] and so [...] if every country is training their LLMs, and they can just give any data to their LLM, and then it will speak like a, you know, a parrot."  Tied to this was a related concern about who, or what, was checking these outputs. As one participant [IR3] observed, "there was a huge focus on human evaluation and human raters and all that. But now, because it's cheaper and faster, to just have a prompt running." 

A smaller number of participants raised concerns about organizational consequences beyond model behavior. Job displacement came up in two interview cases. One participant [IR4] described automating the work behind customer support: “for example, for [product name], when you call customer support, you're actually calling one of our human agents. It's a BPO business. And now, I'm on the ML team trying to automate a lot of that." Another participant [IR10] described a similar tension in their own work: "there's a lot of non-billable work that consultants do, which extends their work weeks to 60, 70 [hours]. So we started targeting those areas which were non-billable to help them really focus on work that they want to do and automate away the work that they don't want [...] but maybe that could be a potential outcome as well -to automate away the consultant's job, and like, reduce the number of people in the organization or something." Additionally, in response to the survey question “Describe the biggest ethical challenge your organization faces with AI/ML model development and deployment”, one survey respondent wrote: “The replacement of jobs/people with AI. People at our company are losing their jobs to automation, specifically phone sales.” [SR23]. 

Liability was also raised in one interview case, where a participant [IR14] asked, "if its [AI models] HIPAA compliant, and if for example, I broke my shoulder, if it said, oh, don't worry, bro, you'll be fine, and it became worse. Then who is to blame? Am I to blame for trusting an AI model?"

\subsection{Organizational Governance}

When asked how their organizations addressed potential ethical issues, participants described governance arrangements that ranged from dedicated, named structures to little more than a conversation among teammates as issues arose. One participant described a structure built to account for each individual model they trained: "the model governance team [...] they are the ones who approve a specific set of models and algorithms [...] If I'm not able to explain that model end-to-end, they will not allow me to use that model" [IR2]. Another participant whose product is also used by under-18 users described a dedicated entity within their organization: "Oh, yeah, so we have an entire safety organization, which is substantial, because we have only five or six, what we call organizations and so a lot of the projects, they are safety first. For us, safety is an existential threat, maybe more specific to our company than some others" [IR12]. In these two cases, the entities assessing ethical issues have a structure, a title, and individually defined roles. One survey respondent described a similar structure, writing about these actions that their organization had taken: “Dedicated DS time to test and improve internal fairness analysis tool to make fairness analysis easy and streamlined. Annual required trainings on AI/ML ethics. Added more stringent requirements from a board of reviewers before deployment.” [SR30].

For some participants, their internal structure was limited to what the client required or asked for. One participant described compliance training required by the client because of the nature of their data: "We deal with financial data and delicate, sensitive data, so we do have these compliance trainings, including SOC 2 compliance." [IR7]. Another participant, who described having no internal governance team, pointed to a client-driven sign-off gate before deployment instead: "[on data privacy] we just do the due diligence, and then we put the evidence in the mail that we are not storing the data... then only we get the permission [from client] " [IR13]. In both cases, the participant pointed to the client, not an internal mandate, as the reason the process existed at all.

For many participants, though, governance looked less like any process and more like ad hoc decisions made by technical or product teams. One participant put this plainly: "We don't really have processes in place [...] It's a very small team. The process is essentially just a conversation in that sense" [IR10]. One participant compared their ethical governance to “almost like filing a bug [report]” [IR3]. Another participant felt that the nature of ethical structures reflects the organization's size, contrasting their own experience at a small and a large organization, “so right now, the team is small, so these checks are done technically by the technical team. Otherwise, in my previous company, we also had a customer support and customer excellence team, so these teams would typically take our algorithms and try to deploy them with the customer, understanding their issue, and then relay back critical findings to the algorithmic team” [IR14]. One survey participant, in response to the question “Describe an action your organization has taken to address an AI/ML ethics concern”, wrote: “An action that we did was write a section on AI Usage in the documentation white paper for the project we were working on. We provided details about implications of using AI, our intentions, and touched on overreliance.” [SR3].

Even when some structure existed, participants sometimes felt their organization's response fell short of what they believed should have happened. The participant [IR12] who previously described their organization’s safety organization also described its growth as a reaction rather than an anticipation: "I'm sad that we did it late after a lot of public backlash [...] I feel like we were more reactive [than] proactive, and that's the part that I'm not too happy about" [IR12]. Another participant drew a thin line between what was illegal and what often occurred, "I guess nothing illegal happens, but there's a lot of stuff that is done against the spirit of the law. So [...] let's say we can't discriminate based on age [...] but in order to make the model work, we can just put in a variable [that is correlated with age] so stuff that doesn't break the law, but it's still so closely correlated" [IR9]. Multiple survey participants expressed the same sentiment by providing responses to the question “Describe one thing you would change about how your organization approaches AI/ML ethics.” [SR17] wrote: “I don't think there are enough training specifically towards DS, DE, MLE to ensure that we are aware of the potential ethical issues that our work could cause. I believe there needs to be regular official 'data ethics' training to remind everyone.” Additionally, [SR24] had a strong negative opinion of their organization’s approach, writing: “To actually deeply consider AI ethics at all. I am frustrated with the total lack of consideration for very real concerns I have.” 

In contrast with the interviews, two survey participants believed their organizations have been unnecessarily reluctant to adopt AI and ML methods or tools, with one participant writing: “Innovation is halted by fears around data protection - we should start to build and develop features using synthetic data to be able to demonstrate AI tooling first, then work out how to approach real world scenarios with a clear understanding of what data is actually required and how to host these models.” [SR31]. However, the overall patterns we found in the interviews were echoed in the survey responses. Asked who held final approval for deploying an ML system, more than half of respondents (53\%) pointed to project or product teams themselves, rather than a dedicated AI/ML ethics or governance board (16\%) or executive leadership (19\%). A similar split appeared for written policy: about a third of respondents (34\%) described detailed, strictly enforced policies, while more than half (53\%) reported either no written policy or a broad policy left open to interpretation.

\section{Discussion and Future Work}

%paragraphs summarizing results and potential reasons for them: algorithmic bias & fairness not being too understood or taken seriously; data privacy always left to data engineering; interpretability for highly regulated industries only; explainability for regulated industries and for unregulated industries (for improving models); lack of AI governance across the board.
Our study has several limitations that should be considered when interpreting the findings. First, our results are based on a relatively small sample of industry practitioners (14 interview participants and 32 survey respondents). This partly reflects the relatively narrow population of practitioners who both work with ML systems in production environments and are willing to discuss organizational practices related to ethical issues. While this sample size did not allow us to perform cross-sectional analyses or statistical tests, it enabled us to gather rich accounts of how practitioners encounter and address ethical issues in their daily work. Second, our recruitment focused specifically on practitioners who deploy and maintain ML systems in production environments. As a result, our study does not fully capture the perspectives of other stakeholders who may influence ethical practices around ML systems, such as legal teams or policy specialists. At the same time, this focus allowed us to examine ethical issues that arise during the operational stages of ML systems – something that is relatively underrepresented in existing research on responsible ML, which has often focused on model development in labs or on policy perspectives. Third, the geographic distribution of our participants was uneven, with the majority based in North America. Because regulatory frameworks can shape how organizations approach ethical AI practices, practitioners working in regions with different regulatory contexts, such as the European Union, may encounter different institutional constraints and governance structures. Finally, our findings rely on self-reported accounts of workplace practices. Direct observation of organizational processes around machine learning development is often difficult due to confidentiality and proprietary constraints, and participants may therefore selectively recall particular incidents or experiences. Despite these limitations, the accounts collected in this study provide useful novel insights into how practitioners describe and navigate ethical challenges in production ML systems, and there was some evidence of response saturation in the interviews. Future research could focus on collecting a larger sample that is more geographically diverse and contains more interviews with participants in more highly-regulated domains.

There were several differences between the interviews and surveys that were surprising. Those who filled out the survey were much more likely to claim that bias and fairness were important in their role, that fairness assessments were done, and that they used techniques to mitigate harms related to fairness. We also noticed that providing explanations externally was far more common in our survey responses, and non-existent in our interviews. As discussed in the interviews, AI governance was mostly informal without any written guidelines, in contrast with our survey responses, where written policies were far more common. Our surveys had a higher representation of government and healthcare organizations, which may explain some of this divergence. 

The focus of this work was restricted to ethical issues in ML rather than broader genAI systems. While LLM- or genAI-related considerations were occasionally discussed in the interviews, future work could focus specifically on LLM and genAI systems. At present, many organizations are still experimenting with LLMs, whereas traditional ML systems are more mature and widely deployed, even in non-tech industries. Future research could also examine product management teams, to better understand how ethical considerations are integrated into the product development lifecycle, or safety and governance teams to understand their role and authority in shaping AI governance policy within organizations. 

Given that technical mitigations exist for many ethical issues, it is important to understand how accessible those solutions are to practitioners. Data governance, as reflected in our results, appears to be a more mature discipline, and the software and infrastructure tools used by data engineering teams often include features that support data governance, such as data access controls and anonymization. Future research could address whether ML tools and platforms provide sufficient support for governance practices, such as bias and fairness metric monitoring, privacy-preserving modeling, and explainability and transparency methods.

\section{Conclusions}

This research study revealed the prevalence and awareness of ethical risks and the technical hands-on approaches to mitigation for a sample of data science practitioners working in a variety of organizations. A notable finding from the interviews is the lack of attention given to bias and fairness, even in heavily regulated industries, while survey responses showed widespread use of providing model explanations externally. Privacy issues are taken seriously by all, although smaller organizations demonstrate less discipline around setting up and following data governance processes.  

This study also provides an empirical view of how ethical issues are encountered and addressed within the MLOps pipeline. Understanding how organizations address these issues can help promote collaborations between academia and industry. Academic researchers should be aware of industry practices, informing the development of new practical and adoptable approaches to risk mitigation and ML/AI governance. These findings highlight the need for approaches that are better aligned with ML system development practices, given the relatively few methods that were discussed during interviews. Additionally, ethics training was a recommended necessity by several participants. Standardized training to increase awareness, along with accessible technical solutions, could provide immense value in implementing responsible ML systems. However, we noticed clear evidence that organizational culture is the most important indicator of risk mitigation. Without top-down leadership, whether adopted voluntarily or compelled through regulation, and without consensus-driven AI governance processes, even the most vocal engineer may be unable to ethically perform their job to their satisfaction.

\begin{acks}
TBD
\end{acks}

\bibliographystyle{ACM-Reference-Format}
\bibliography{mlopsethics}

\appendix

\section{Participant Demographics}
\label{app:data_table}

\begin{table}[htbp!]
\centering
\caption{Participant demographics: role, industry, and employer size.}
\label{tab:demographics}
\begin{tabular}{llr}
\toprule
\textbf{Category} & \textbf{Value} & \textbf{N} \\
\midrule
\multirow{10}{*}{Role}
 & AI Engineer                     & 3 \\
 & AI Engineer Intern              & 1 \\
 & AI Lead                         & 1 \\
 & CTO                             & 1 \\
 & Data Analyst                    & 1 \\
 & Data Analytics Manager          & 1 \\
 & Data Engineer                   & 2 \\
 & Data Scientist                  & 19 \\
 & Operations Research Scientist   & 1 \\
 & Product Manager                 & 1 \\
 & Software Engineer               & 1 \\
\midrule
\multirow{7}{*}{Industry}
 & Cybersecurity                            & 1 \\
 & Education                                & 1 \\
 & Energy / Utilities                       & 1 \\
 & Finance / Banking / Insurance            & 3 \\
 & Government / Public Sector / NGO         & 3 \\
 & Healthcare / Pharmaceuticals             & 9 \\
 & Technology / Software                    & 14 \\
\midrule
\multirow{4}{*}{Employer Size}
 & 1--100      & 10 \\
 & 101--1000   & 7 \\
 & 1001--10000 & 6 \\
 & 10000+      & 9 \\
\bottomrule
\end{tabular}
\label{survey}
\end{table}

\section{Interview Protocol} 
\label{app:interviews}

\subsection{Background Questions}

\begin{enumerate}
\item What is/was your role, and what were your primary responsibilities?
\item Are you currently developing or deploying an ML system? What type of system is it? Time series, Decision Tree, etc.? 
\item What is the approximate size of the team that you are familiar with that is developing and deploying this model? Approximate size of company? 
\end{enumerate}

\subsection{Ethics Integration}

\begin{enumerate}
    \item In the ML pipeline you are currently working on, have any ethical considerations arisen? During any phase from data collection to model deployment or monitoring? Follow up as needed
    \item Are there any existing approaches for addressing ethical concerns in your ML systems? Who is generally involved in these?
\end{enumerate}

\subsection{Specific Implementations}

\begin{enumerate}
    \item Have you encountered any of these in the past? And if so, have you implemented any tools or methodologies to deal with them? 
    \begin{itemize}
        \item Model fairness and bias
        \item Data privacy
        \item Model transparency and explainability
        \item System monitoring for ethical concerns
    \end{itemize}
    \item How do you measure or evaluate the effectiveness of these implementations?
\end{enumerate}

\subsection{Challenges, Gaps, and Future Directions}

\begin{enumerate}
    \item According to you, what are the main challenges your team faces in implementing ethical ML practices? 
    \item Do you recall any ethical consideration that couldn’t be adequately addressed by the tools, methodologies, and processes you have in place? 
    \item If it were up to you, would you change or improve any aspect of your existing ethical ML practices? Any emerging ethical challenges that you anticipate in your ML systems in the future?
\end{enumerate}

\section{Survey Instrument}
\label{app:surveys}

\subsection{Descriptive Information}

\begin{itemize}
\item Which best describes your current role? (Data Scientist; Machine Learning Engineer; Data Engineer; Software Engineer; Product Manager; AI Engineer; Other)
\item What industry sector does your organization operate in? (Technology / Software; Finance / Banking / Insurance; Healthcare / Pharmaceuticals; Manufacturing / Supply Chain; Retail / E-commerce; Government / Public Sector / NGO; Energy / Utilities; Other)
\item Size of your organization (approximate total employees)? (1-100; 101-1000; 1001-10000; 10000+)
\item Which types of AI/ML systems are deployed in your organization? (Predictive models (e.g., forecasting); Natural language processing (e.g., chatbots, sentiment analysis); Computer vision (e.g., image recognition); Recommender systems; Autonomous systems (e.g., robotics); Generative AI (e.g., text/image/video generation); Other)
\end{itemize}

\subsection{Data Privacy}

\begin{itemize}
\item Which of the following best describe how your organization handles personal data used in the training of AI/ML systems? (All personal data is anonymized or pseudonymized before use; Technical privacy-preserving methods are used such as differential privacy or federated learning; Personal data is used with explicit consent from individuals; Personal data is used based on inferred or implied consent; No personal data is used in AI/ML systems; Not sure; Other)
\item Which of the following best describe how your organization handles personal data used in AI/ML systems' inference or operationalization? (Only necessary data is collected and all PII is anonymized; Technical privacy-preserving methods are used such as federated learning; Other privacy-preserving AI/ML model approaches are used; No personal data is collected during inference; Not sure; Other)
\item Does your organization perform regular audits (at least once per year) to assure data privacy compliance? (Yes, internally and externally audited; Yes, internally only; No regular audits; Not sure; Other)
\end{itemize}

\subsection{Bias and Fairness}

\begin{itemize}
\item Are algorithmic bias and fairness testing part of your organization's AI/ML development process? (Yes, mandatory for all systems before deployment; Yes, but only for certain relevant systems; Rarely or informally performed; Never performed; Not sure; Other)
\item If bias/fairness testing is done, which methods are used? (Statistical disparity analysis across demographic groups (e.g. statistical parity, predictive parity, etc.); Dataset-level auditing and balancing to reduce bias; Stress- and sensitivity-testing of models; Not applicable; Other)
\item If bias/fairness testing is done, what solutions are implemented if significant bias/unfairness is detected? (New models are trained using any one of a number of bias-reduction methods (e.g. data-reweighting); The model will be deployed and the bias will be mitigated with post-processing methods (e.g. calibrating thresholds); The model will be deployed as-is; Not applicable; Other)
\end{itemize}

\subsection{Tansparency and Explainability}

\begin{itemize}
\item How are AI/ML model decisions explained to internal stakeholders? (Formal documentation (e.g. model cards, datasheets, post-hoc explainability methods such as LIME/SHAP); Interactive dashboards or visualization tools; Informal explanations in meetings/emails; No explanation is provided; Not sure; Other)
\item How are AI/ML decisions explained to external users or affected parties? (Detailed public documentation or reports; High-level summaries or disclaimers; On-demand explanations for individual cases; No explanation is provided; Not sure; Other)
\end{itemize}

\subsection{ML/AI Governance}

\begin{itemize}
\item Who has final approval for deploying AI/ML systems into production in your organization? (A dedicated AI/ML ethics or governance board; Executive leadership (CEO, CTO, etc.); Project and/or product teams; No formal approval process; Not sure; Other)
\item Does your organization have written policies or guidelines on responsible AI/ML model development and deployment? (Yes, detailed and strictly enforced; Yes, detailed but loosely followed; Yes, but only a high-level summary and open to interpretation; No written policies; Not sure)
\end{itemize}

\subsection{Open-ended Questions}

\begin{itemize}
\item Please describe a specific action your organization has taken, if any, in 2025 to address an AI/ML ethics concern.
\item What is the biggest ethical challenge your organization faces with AI/ML model development and deployment right now?
\item If you could change one thing about how your organization approaches AI/ML ethics in relation to AI/ML development and deployment, what would it be?
\end{itemize}

\section{Codebook}
\label{app:codebook}

\begin{table}[t]
\centering
\small
\caption{Condensed codebook (see supplementary materials for full codebook, including zero-count codes).}
\label{tab:codebook}
\begin{tabular}{p{2.3cm}p{4.3cm}r}
\toprule
\textbf{Subcategory} & \textbf{Code} & \textbf{N} \\
\midrule
Company Maturity & Mature company & 12 \\
 & Startup & 1 \\
\addlinespace
Regulation & Highly regulated & 4 \\
 & Not highly regulated & 7 \\
\addlinespace
Work Domain & LLM or other GenAI & 6 \\
 & Traditional ML & 10 \\
\midrule
Bias/Fairness Practice & Never performed -- not relevant & 5 \\
 & Never performed -- relevant & 3 \\
 & Only for certain relevant systems & 2 \\
 & Rarely or informally performed & 1 \\
\addlinespace
Emerging Issues & GenAI issues (hallucinations, validation) & 6 \\
 & Replace humans with AI & 6 \\
 & Data Privacy & 1 \\
\addlinespace
Privacy Audits & No regular audits & 5 \\
 & Internally audited & 2 \\
 & Internally \& externally audited & 1 \\
\midrule
Bias/Fairness Mitigations & Not applicable & 4 \\
 & None & 3 \\
 & Post-processing & 2 \\
\addlinespace
Privacy Mitigations & No personal data is used & 7 \\
 & Anonymization/pseudo-anonymization & 6 \\
 & Privacy-preserving methods & 1 \\
\addlinespace
GenAI Mitigations & Guardrails -- pre-processing & 4 \\
 & Guardrails -- post-processing & 4 \\
 & Locally hosted models only & 1 \\
\addlinespace
Transparency (external) & No explanation provided externally & 4 \\
 & On-demand explanations & 4 \\
 & Not sure & 2 \\
\addlinespace
Transparency (internal) & Formal documentation & 5 \\
 & No explanation provided & 5 \\
 & Interactive dashboards & 2 \\
\midrule
Approval Process & No formal process & 9 \\
 & Governance board & 4 \\
 & Domain experts & 2 \\
 & Legal team & 2 \\
\addlinespace
Written Guidelines & No written guidelines & 5 \\
 & Strictly enforced & 2 \\
\bottomrule
\end{tabular}
\end{table}

\end{document}